%% file: main.tex
\documentclass[10pt,conference]{IEEEtran}
\IEEEoverridecommandlockouts
\usepackage{cite}
\usepackage{amsmath,amssymb,amsfonts}
\usepackage{pifont}
\usepackage[noend]{algpseudocode}\usepackage{graphicx}
\usepackage{textcomp}
\usepackage{xcolor}
\usepackage{fancybox}
\usepackage{tabularx}
\usepackage{listings}
\usepackage{verbatim}
\usepackage{longtable}
\usepackage{adjustbox}
\usepackage{multirow}
\usepackage{amsmath,amsfonts}
\usepackage{fancyhdr}
\usepackage{graphicx}
\usepackage{textcomp}
\usepackage{xcolor}
\usepackage{subcaption}
\usepackage{algpseudocode}
\usepackage{enumitem}
\usepackage{float}
\usepackage{graphicx}
\usepackage[normalem]{ulem}
\usepackage{url}
\usepackage[hidelinks]{hyperref}
\usepackage[table]{xcolor}
\usepackage{float} 
\usepackage{spreadtab} 
\usepackage{algorithm}
\usepackage{algorithmicx}
\usepackage{algpseudocode}
\usepackage{booktabs}
\usepackage{makecell}
\usepackage{microtype}
\usepackage{xcolor}
\usepackage{graphicx}

\usepackage{tikz}
\usetikzlibrary{arrows.meta, positioning, calc, bending}

\usepackage{colortbl}
\definecolor{tablegray}{gray}{0.95}

\newcommand{\commenthm}[1]{{\color{blue} (HM: #1)}}
\newcommand{\new}[1]{#1}

\def\BibTeX{{\rm B\kern-.05em{\sc i\kern-.025em b}\kern-.08em
    T\kern-.1667em\lower.7ex\hbox{E}\kern-.125emX}}
\begin{document}

\title{SysConAgent: An LLM-based Agentic Approach for Automated System Level Concurrency Bug Reproduction}
\def\Name{\textit{SysConAgent}} 
\newcommand{\ignore}[1]{}

\author{
\IEEEauthorblockN{Hasan Masum, Mehreen Rashid, Tarannum Shaila Zaman}
\IEEEauthorblockA{
\textit{University of Maryland Baltimore County }\\
Maryland, USA\\
hmasum1@umbc.edu, mrashid2@umbc.edu, zamant@umbc.edu}
}

\maketitle

\begin{abstract}
Reproducing system-level concurrency bugs is challenging because it requires failure-inducing inputs from multiple processes along with the system-call interleaving that triggers the bug. Recent work introduces semi-automated techniques that simplify reproduction, but these approaches still require substantial manual effort. In parallel, although LLM-based fully automated methods achieve strong performance in other software domains, their application to system-level concurrency bugs remains unexplored. To address this gap, we present \Name{}, the first fully automated multi-agent framework for system-level concurrency bugs that mirrors the three-step process followed by human developers: analyze, plan, and reproduce. \Name{} uses tool calling and structured reasoning over bug reports from systems such as Red Hat Bugzilla, Debian, and GNU debbugs to infer plausible reproduction scenarios. It then generates a set of executable plans and iteratively refines them using feedback from an execution agent. If a batch of scenarios fails, \Name{} updates the plan and continues the search in a closed loop. We evaluate \Name{} using five state-of-the-art models from the GPT(GPT-5.4, GPT-5.4-mini, GPT-4o) and Gemini families (Gemini-2.5-flash, and Gemini-3.1-flash-lite). Our results on 24 system-level concurrency bugs show that \Name{} reproduces up to \new{$95.8\%$} of them at Pass@1 and requires an average of \new{3.2 minutes} per bug.

\end{abstract}


\begin{IEEEkeywords}
Automated Bug Reproduction, Multi Agent, Large Language Model, System-Level Concurrency Bugs
\end{IEEEkeywords}

\input{sections/introduction.tex}

\input{sections/background-motivation}

\input{sections/approach}

\input{sections/evaluation.tex}

\input{sections/results}

\input{sections/related-work}

\input{sections/threats}

\input{sections/conclusion}

\section{Acknowledgment}
This work was supported in part by NSF grants CCF-2348277 and CCF-2518445 \cite{2024nsf....2348277Z}.

\bibliographystyle{IEEEtran}
\bibliography{updated}


\end{document}

%% file: sections/introduction.tex
\section{Introduction}
\label{sec:intro}

System-level concurrency bugs are difficult and time-consuming to reproduce because they arise from rare interactions between concurrent processes and shared operating-system resources~\cite{
yu2017descry, zaman2019scminer}. Unlike thread-level races within a single program, these bugs often involve multiple independent processes that interact through files, directories, permissions, or other operating-system resources. A failure may occur only when a specific sequence of system calls is interleaved in a particular order, making the failure highly dependent on timing and execution context~\cite{zaman2026syspro}.

When such bugs are reported publicly, the available information often appears in bug-tracking systems such as Red Hat Bugzilla~\cite{redhat}, Debian BTS~\cite{debian}, and GNU Debbugs~\cite{gnudebbugs}. These reports may include descriptions, discussions, affected versions, and partial reproduction hints. However, they are written in natural language and are rarely complete enough to serve as executable reproduction specifications. In particular, they often omit the target process input, pair process input, shared resource, timing window, or system-call interleaving needed to trigger the failure. \new{We conducted an empirical study of 24 program-level bugs, to examine whether each report explicitly states the information needed for reproduction. The first two authors independently labeled each of the 24 bugs on whether its report explicitly states (i) the target process input, (ii) the pair process input, and (iii) any system call involved in the racing interleaving. We manually reproduced all 24 bugs to confirm them and to build their reproduction environments. Disagreements in labeling were resolved through discussion. We found that 45.83\% describe the target process input, only 16.67\% mention the pair process input that races the victim, and just 41.67\% name any of the system calls involved in the race.} Thus, even when a report identifies the affected program, the affected process and the system-call interleaving that actually opens the race window are frequently left unstated. 
Consequently, reproducing these bugs from reports requires inferring missing execution details and translating incomplete textual descriptions into concrete reproduction scenarios ~\cite{zaman2026syspro, 10.1145/3696630.3728701}.

Existing techniques~\cite{rattanasuksun2016rrf, yu2017descry, zaman2022redpro, zaman2026syspro} make progress in this area, but they still require substantial manual effort or execution evidence that public bug reports often lack. For example, these approaches rely on developer-provided inputs, failed-execution logs, manually identified resources, or fixed analysis pipelines to build reproduction scenarios~\cite{rattanasuksun2016rrf, yu2017descry, zaman2026syspro}. As a result, automatically reproducing bugs from incomplete natural-language reports remains challenging. Existing techniques do not automatically generate bug-inducing inputs from bug reports. Generating test cases for system-level concurrency bugs is particularly difficult because reproduction requires inputs for all participating processes. Moreover, existing research does not generate inputs for paired or racing processes, either automatically or manually.

These gaps motivate an approach that can reason beyond surface-level report content and construct plausible executable scenarios from incomplete evidence.
We therefore present \Name{}, a fully automated LLM-based multi-agent framework for reproducing system-level concurrency bugs from natural-language bug reports by coordinating specialized agents across the reproduction workflow. Our framework aims to automate the steps needed to reproduce these bugs from available bug-report content.

\Name{} operates through an orchestrated multi-agent workflow with three phases: analysis, planning, and iterative reproduction. In the analysis phase, it extracts structured bug context from the raw report and enriches incomplete information using external knowledge such as system-call documentation, source-code context, and related bug reports. This enriched context helps the system reason about possible process interactions and missing reproduction details that are not explicitly stated in the report. In the planning phase, \Name{} converts the enriched context into ranked candidate reproduction scenarios, each specifying setup steps, a target process command, pair process commands, and relevant system calls. In the reproduction phase, it generates executable Bash scripts, runs them in Docker-based~\cite{docker} environments, and uses Intel Pin instrumentation~\cite{Pin_A_Dynamic_Binary_Instrumentation_Tool} to detect race windows during execution. \new{A Verifier then compares repeated happy-path and reproduction runs, using the execution logs and Pin traces as evidence, to decide whether the reported bug was reproduced}. When scenarios fail, execution evidence is used to refine subsequent attempts and continue the iterative reproduction process. 

We evaluate \Name{} on 24 real-world concurrency bugs using five large language models. With GPT-5.4, \Name{} reproduces \new{$95.8\%$ ($23/24$)} of the bugs at Pass@1, and it reaches a verdict in about \new{$3.2$} minutes per bug on average, compared to $8.9$ minutes for the semi-automated SysPro baseline that also needs manual test-case creation. Each run is cheap, costing between \new{$\$0.017$ and $\$0.125$} depending on the model. \new{The ablation study with GPT-5.4-mini (Section~\ref{sec:rq2}) shows that the iterative feedback loop is the largest driver of success, recovering bugs that the first plan misses and improving Pass@1 by up to $41.7$ percentage points.} \Name{} also improves as the backing model improves as we show within both the GPT and Gemini families, the newer frontier model reproduces strictly more bugs with no change to the framework.
In summary, we make the following contributions in this paper:

\begin{itemize}
\item We propose \Name{}, the first LLM-based multi-agent framework that fully automates the reproduction of system-level concurrency bugs directly from bug reports.

\item We implement \Name{} and conduct an empirical study to evaluate its effectiveness and efficiency on real-world system-level concurrency bug reports collected from multiple open-source bug repositories. The replication package is available at: \textcolor{blue}{https://doi.org/10.6084/m9.figshare.35048536}

\ignore{
\item We make a new formulation of this problem as an agentic reasoning task, where reproduction requires extracting incomplete report context, enriching missing technical details, planning process interactions, generating executable scripts, and validating outcomes through execution feedback.

\item We make \textsc{SysConAgent}, a three-phase framework that decomposes reproduction into analysis, planning, and iterative execution, where specialized agents generate candidate scenarios, test them in Docker-based vulnerable environments with dynamic instrumentation, and use execution feedback to refine later reproduction attempts.}

\end{itemize}

%% file: sections/background-motivation.tex
\section{Background and Motivation}

\ignore{
\subsection{LLM-based Multi-Agent Systems}

Multi-agent systems decompose complex tasks into specialized agents that collaborate through a coordinated workflow \cite{wu2023autogen, tran2025multi, abou2025agentic}. Rather than relying on a single model invocation, these systems coordinate multiple task-specific steps through an orchestrator that manages agent interactions, information flow, and task execution. Recent advances have enabled agents to interact with external tools and knowledge sources, allowing them to retrieve domain-specific information and augment their decision-making capabilities. Multi-agent systems also commonly employ iterative feedback mechanisms, where the outputs of downstream stages are used to refine subsequent decisions and recover from failures. Such architectures have demonstrated promising results in complex software engineering tasks, including code generation, bug analysis, and automated debugging. These capabilities make multi-agent architectures particularly suitable for software engineering tasks that require structured reasoning, planning, and adaptation across multiple stages of execution~\cite{tran2025multi}~\cite{abou2025agentic}.
}

In this section, we first define some background definitions. We then present a motivating example and discuss the challenges of reproducing system-level concurrency bugs from bug reports. Finally, we define our problem.
\subsection{Orchestrator}
In multi agent system, a central orchestration agent (Orchestrator) acts as the control plane. It takes a complex problem and delegates sub-tasks to highly specialized subagent and coordinate the sub-agents~\cite{msft2026orchestration}~\cite{guo2024llmma}. \new{We adopt a sequential orchestrated design because reproducing system-level concurrency bugs decomposes into a well-defined sequence of stages whose ordering and feedback loops we want
to control explicitly rather than delegate to a single agent. }

\subsection{Motivating Example}
\label{motivatingexample}

\begin{figure}[t]
    \centering
    \includegraphics[scale=0.43]{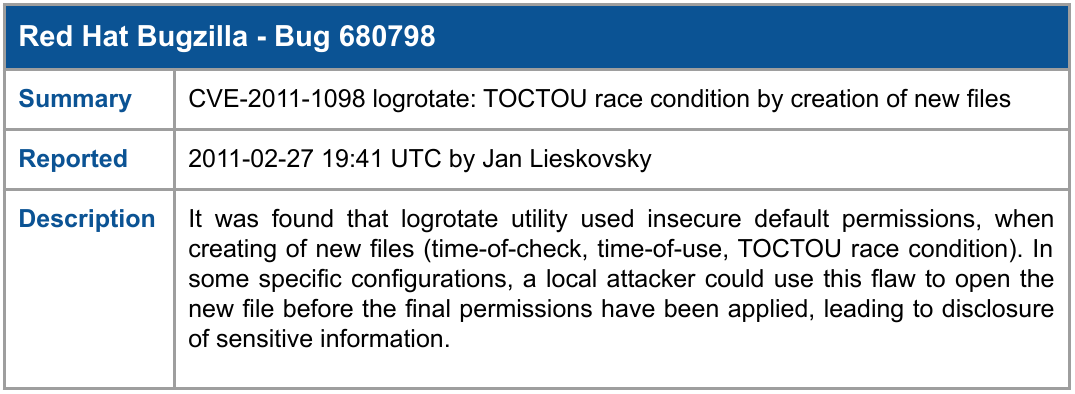}
    \caption{Red Hat Bug (RHB) \#680798}
    \label{fig:bug_680798}
\end{figure}

System-level concurrency bugs arise from unintended interactions between concurrent processes accessing shared operating-system resources. As these bugs manifest only under rare execution interleavings, they are inherently nondeterministic and difficult to reproduce consistently~\cite{yu2017descry, zaman2026syspro, zaman2019scminer}. Figure~\ref{fig:bug_680798} shows a representative bug report from the Red Hat Bugzilla repository, Red Hat Bug \#680798~\cite{rhb680798}, describing CVE-2011-1098, a TOCTOU vulnerability in the \textit{logrotate} utility. The report states that \textit{logrotate} creates new log files using insecure default permissions before applying the intended permissions, allowing a local attacker to access the file during this interval and potentially disclose sensitive information. While the report identifies the vulnerability, affected software, and high-level cause, it omits the low-level execution details needed for reproduction.

\begin{table}[tb]
\centering
\resizebox{\columnwidth}{!}{%
\begin{tabular}{|l|l|}
\hline
\textbf{Correct Order} & \textbf{Buggy Order} \\
\hline
\texttt{\textcolor{green}{logrotate.openat(app.log)}} & \texttt{\textcolor{red}{logrotate.openat(app.log)}} \\
\hline
\texttt{\textcolor{green}{logrotate.fchmod(app.log)}} & \texttt{attacker.openat(app.log)} \\
\hline
\texttt{attacker.openat(app.log)} \textcolor{red}{fails} & \texttt{\textcolor{red}{logrotate.fchmod(app.log)}} \\
\hline
 & \texttt{attacker.read(app.log)} \\
\hline
\end{tabular}%
}
\caption{Correct and buggy interleavings for Red Hat Bug \#680798}
\label{tab:logrotate-interleaving}
\end{table}

At the system level, the vulnerability arises from the interaction between the \textit{logrotate} process and a pair attacker process accessing the same file. During log rotation, \textit{logrotate} invokes \texttt{openat()} to create a new log file and subsequently calls \texttt{fchmod()} to apply the intended permissions. The vulnerability manifests only if the attacker accesses the file between these two system calls, creating a vulnerable system-call interleaving. To reproduce this bug, we need three pieces of information: the bug-inducing inputs for the target process, the pair process, and the buggy interleaving of system calls that triggers the issue.
\begin{figure*}[hbt!]
\centering
\includegraphics[width=\linewidth]{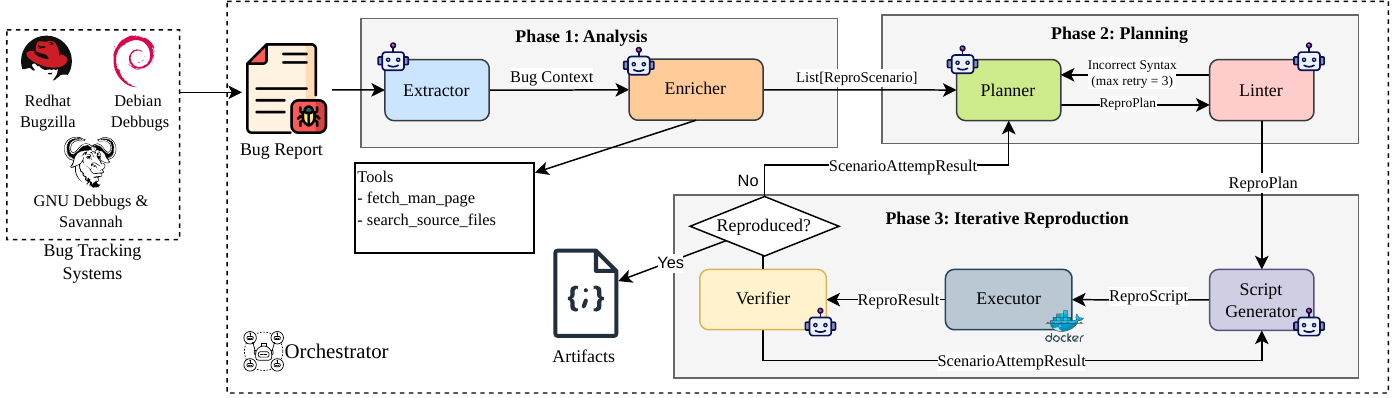}
\caption{\new{Overview of \Name{}}}
\label{fig:architecture}
\end{figure*}

\noindent\textbf{Target process input.}
The target process input is \texttt{logrotate -f config.conf}, which invokes the vulnerable \textit{logrotate} execution. The configuration file specifies the log file to be rotated and forces \textit{logrotate} to create a new log file during the rotation process. This execution opens the race window because the new file is created before the intended final permissions are applied. 

\noindent\textbf{Pair process input.}
The pair process input is \texttt{cat app.log}, which attempts to read the newly created log file during the vulnerable window. This process races with \textit{logrotate} by accessing the log file after it has been created but before \textit{logrotate} finishes applying the correct permissions.

\noindent\textbf{Buggy interleaving.}
Table~\ref{tab:logrotate-interleaving} illustrates the system-call ordering that exposes the vulnerability. In the correct order, \textit{logrotate} creates the log file and applies the intended permissions before the attacker can access it. In the buggy order, the attacker opens the file after \textit{logrotate} calls \texttt{openat()} but before \textit{logrotate} calls \texttt{fchmod()}. This interleaving allows the attacker to read the file while it still has insecure default permissions, leading to the information-disclosure behavior described in the bug report.

\subsection{Challenges in Reproducing System-Level Concurrency Bugs}

Although bug reports provide valuable information about observed failures, they rarely contain all the details needed for reliable reproduction. The \textit{logrotate} example highlights this gap. The report describes a TOCTOU vulnerability at a high level, but it does not directly specify the complete target command, pair command, system-call ordering, or execution environment required to reproduce the bug. As a result, reproducing system-level concurrency bugs from bug reports presents several challenges:

\noindent
\textbf{Extracting Relevant Bug Context.}
Bug reports use unstructured natural language and often mix reproduction details with irrelevant discussions. Reproducing a bug requires extracting the root cause, affected version, inputs, and execution steps from this heterogeneous information. In the \textit{logrotate} example, the report states that newly created files may have insecure default permissions, but the reproducer must identify the vulnerable utility, affected file, and triggering conditions from this description.

\noindent
\textbf{Inferring Missing Execution Details.}
Bug reports rarely specify system-call interleavings, participating processes, timing constraints, or execution dependencies. The reproducer must infer these details from the available context. For the \textit{logrotate} bug, the report does not explicitly describe the ordering of \texttt{openat()}, attacker access, and \texttt{fchmod()}. The reproducer must infer that the attacker accesses the file after creation but before the final permissions are applied.

\noindent
\textbf{Constructing Executable Reproduction Scenarios.}
The reproducer must translate the inferred information into executable commands and scripts that coordinate the target and pair processes while preserving the intended execution order. In the running example, this step converts the report into a target command, \texttt{logrotate -f config.conf}, and a pair command, \texttt{cat app.log}, and coordinates their execution so that the attacker accesses the file during the vulnerable window.

\noindent
\textbf{Leveraging External Knowledge.}
Bug reports alone are often insufficient for reproduction. The reproducer must use external knowledge from system-call documentation, source code, and related bug reports to resolve ambiguities and construct feasible scenarios. For example, reproducing the \textit{logrotate} bug requires understanding how \texttt{openat()} creates files, how \texttt{fchmod()} modifies permissions, and how the configuration file controls log rotation.

\noindent
\textbf{Iterative Refinement.}
A generated reproduction scenario may fail due to incorrect assumptions, missing setup steps, or inaccurate timing. The reproducer refines subsequent attempts using evidence from previous executions. In the \textit{logrotate} example, an initial script may fail if the attacker command executes too early or too late, requiring adjustments to the coordination between the target and pair processes.

To address these challenges, we propose \Name{}, an effective framework that combines information extraction, knowledge augmentation, scenario generation, executable script synthesis, and iterative refinement.

\subsection{Problem Statement}
We define the system-level concurrency bug reproduction from bug reports problem as follows. Given a bug report and the source code of an application, the goal is to extract the inputs for the target and pair processes and identify the system-call interleaving described in the bug report, either explicitly or implicitly, to deterministically reproduce the observed failure.

%% file: sections/approach.tex
\section{Approach}

In this section, we present \Name{}, a fully automated multi-agent framework to reproduce system-level concurrency bugs.
It takes an unstructured bug report and breaks down the reproduction into sub-tasks, which are assigned to specialized sub-agents. We use a sequential orchestration pattern~\cite{msft2026orchestration} to chain sub-agents in a predefined, linear order.




{Figure~\ref{fig:architecture} shows that \Name{} operates in three major phases: \textit{analysis}, \textit{planning}, and \textit{reproduction}. In these three phases, \Name{} comprises seven specialized sub-agents. 
The \textit{Orchestrator} is the central
coordinator.  It accepts a \texttt{BugReport} object containing the raw
description text, an optional \texttt{bug\_id} identifying a pre-configured
scenario.  The orchestrator chains
the agents in a defined sequence, manages retry loops, injects feedback from
downstream agents into upstream re-invocations, and writes execution artifacts to
a per-bug artifact directory on disk. 

Algorithm~\ref{alg:workflow} summarizes the workflow. Each sub-agent takes a structured input, invokes the LLM (except the Executor) with a task-specific prompt, and returns a validated structured output. The workflow runs in three phases. The \textit{analysis phase} (lines 1-3) extracts a bug context and enriches it into a scenario hypothesis space. The \textit{planning phase} (lines 5-8) turns these hypotheses into a plan and lints it, retrying until the plan is syntactically valid. The \textit{reproduction phase} (lines 9-17) walks every scenario in the plan, generating, executing, and assessing a script for each one. An outer \textit{batch loop} (lines 4-17) wraps the planning and reproduction phases. When no scenario succeeds, it regenerates the plan from the accumulated evidence and retries, up to $\mathit{maxBatches}$ times. In the following subsections, we present the details of the \Name{} workflow across its different phases.



\begin{algorithm}[t]
\footnotesize
\caption{\Name{} Workflow}
\label{alg:workflow}
\begin{algorithmic}[1]
\Require $\mathit{report}$: BugReport (description, optional $\mathit{bug\_id}$)
\Require $\mathit{maxRetries}$, $\mathit{maxBatches}$
\Ensure $\mathit{result}$: AnalysisResult (plan, attempts, verdict)

\Statex \textit{\underline{Phase 1: Analysis}}
\State $\mathit{ctx} \gets \textsc{Extract}(\mathit{report}.\mathit{desc})$
\State $\mathit{enriched} \gets \textsc{Enrich}(\mathit{ctx})$
\State $\mathit{history} \gets \langle\rangle$

\For{$\mathit{batch} \gets 0$ \textbf{to} $\mathit{maxBatches}-1$}
  \Statex \quad\textit{\underline{Phase 2: Planning}}
  \For{$\mathit{retry} \gets 0$ \textbf{to} $\mathit{maxRetries}-1$}
    \State $\mathit{plan} \gets \textsc{Synthesize}(\mathit{enriched},\,\mathit{history})$
    \State $\mathit{lint} \gets \textsc{Validate}(\mathit{plan})$
    \If{$\mathit{lint}.\mathit{valid}$} \textbf{break} \EndIf
  \EndFor

  \Statex \quad\textit{\underline{Phase 3: Reproduction}}
  \State $\mathit{batchAttempts} \gets \langle\rangle$;\; $\mathit{success} \gets \mathbf{false}$
  \For{$i \gets 0$ \textbf{to} $|\mathit{plan}|-1$}
    \State $\mathit{script} \gets \textsc{Generate}(\mathit{enriched},\,\mathit{plan}[i],\,\mathit{history} \cup \mathit{batchAttempts})$
    \State $\mathit{exec} \gets \textsc{Execute}(\mathit{script},\,\mathit{report}.\mathit{bug\_id})$
    \State $\mathit{verdict} \gets \new{\textsc{Verify}}(\mathit{exec})$
    \State $\mathit{batchAttempts}.\mathit{append}(\textsc{Record}(\mathit{plan}[i],\,\mathit{exec},\,\mathit{verdict}))$
    \If{$\mathit{verdict}.\mathit{reproduced}$} $\mathit{success} \gets \mathbf{true}$ \EndIf
  \EndFor
  \State $\mathit{history}.\mathit{extend}(\mathit{batchAttempts})$
  \If{$\mathit{success}$} \textbf{break} \EndIf
\EndFor
\State $\textsc{WriteArtifacts}(\mathit{report}.\mathit{bug\_id},\,\mathit{plan},\,\mathit{history})$
\State \Return $\textsc{BuildResult}(\mathit{plan},\,\mathit{lint},\,\mathit{history})$
\end{algorithmic}
\end{algorithm}


\subsection{Analysis Phase} In the \textit{analysis phase}, \Name{} extracts structured information from the bug report. Based on the bug report, it generates a possible hypothesis space for the reproduction scenarios. Two sub-agents Extractor and Enricher work in this phase.

\noindent
\textbf{i. Extractor.} The \texttt{Extractor} processes the raw bug report and constructs a \texttt{BugContext} (Alg.~\ref{alg:workflow}, line 1) containing seven structured fields: \textit{root cause} (a single-sentence causal statement), \textit{why factual evidence} (report excerpts that support the root cause), \textit{steps of reproduction} (ordered reproduction steps described in the report), \textit{input test case context} (file sizes, permissions, environment flags, and triggering conditions), \textit{system call interleaving context} (named system calls, race windows, and timing relationships), \textit{version affected}, and \textit{related source code context} (source files and function names). \new{We chose these fields based on our empirical study of the bug reports (Sec.~\ref{sec:intro}) and on the report information that the earlier studies DESCRY~\cite{yu2017descry} and SysPro~\cite{zaman2026syspro} use for reproduction.}

When the report does not provide evidence for a field, the Extractor assigns an empty string instead of inferring a value. For the example bug report,  the Extractor generates a \texttt{BugContext} that identifies the logrotate insecure-default-permissions Time-of-Check to Time-of-Use (TOCTOU) window as the \textit{root cause}. It extracts the phrases ``insecure default permissions'' and ``open the new file before the final permissions have been applied'' as \textit{why factual evidence} and records the TOCTOU race window in the \textit{system call interleaving context}.

\noindent
\textbf{ii. Enricher.}\label{sec:approach-enricher}
\new{The \texttt{Enricher} augments the \texttt{BugContext} (Alg.~\ref{alg:workflow}, line 2) with two evidence sources, which the LLM reaches through two Python tools. The \textit{syscall lookup} tool takes a syscall name and returns its specification, such as its number and description. The \textit{source-code search} tool takes a free-text query and returns the most relevant functions of the program that is installed in the bug's Docker image.} \new{For source-code search, we use the tree-sitter parser~\cite{brunsfeld2026treesitter} to split the C source of each benchmark program into one chunk per function, and store the embedded chunks in a Chroma vector database~\cite{chroma}. At query time, the tool retrieves the nearest chunks of the current bug by vector similarity, and an LLM reranks them to select the top three. The \texttt{Enricher} issues several such queries with different search terms, pools the snippets from all of them, and keeps the top three as related source code snippets. In a separate LLM call without tools, the \texttt{Enricher} then generates a scenario hypothesis space, $\mathit{enriched}.\mathit{scenarios} = \langle s_0, \ldots, s_m \rangle$, where each reproduction scenario includes a description, supporting rationale, and a list of target syscalls. These scenarios provide the next sub-agent, the \texttt{Planner}, with candidate reproduction paths.}

For our motivating example, the syscall lookup identifies \texttt{open}, \texttt{creat}, \texttt{chmod}, and \texttt{fchmod}. Using this information, the \texttt{Enricher} generates a hypothesis space whose primary scenario races an \texttt{open} operation on a newly created log file against logrotate's later permission update. The orchestrator populates the \texttt{bug\_context} field after the LLM call to preserve the extracted context and prevent unintended modifications during enrichment.

\subsection{Planning Phase}
In \textit{planning phase} (Planner and Linter) Planner converts reproduction hypothesis generated by \texttt{Enricher} into a structured \textit{reproduction plan} whose scenarios are ranked by confidence.

\noindent
\textbf{iii. Planner.}
The \texttt{Planner} converts the scenario hypothesis space, $\mathit{enriched}.\mathit{scenarios}$, into a concrete \texttt{ReproductionPlan} (Alg.~\ref{alg:workflow}, line 6). The plan contains an ordered list of \texttt{CommandSequenceScenario} objects, one for each hypothesis, ranked by confidence. Each scenario defines setup commands, a \textit{target process command} that executes the vulnerable process, and a set of \textit{pair process commands} that create the interleaving needed to trigger the bug. Each scenario includes a \texttt{confidence} score in the range $[0,1]$ that reflects how strongly the available evidence supports the reproduction path. The \texttt{Planner} assigns a score of 1.0 only when the bug report explicitly specifies all command arguments, syscall sequences, timing constraints, and environment requirements. Scores in $[0.7, 0.9)$ indicate mostly complete information with minor assumptions, scores in $[0.5, 0.7)$ indicate partial information, and scores below 0.5 indicate high ambiguity. The \texttt{Planner} derives command specifications from the enriched context and does not invent details that are not supported by the available evidence. For all batches after the first, the \texttt{Planner} also receives the \texttt{ScenarioAttemptResult} records from previous batches. It uses this history, truncated to a configurable length per record, to generate plans that account for previously observed failure modes.

For the motivating example, the \texttt{Planner} generates three \texttt{CommandSequenceScenario} objects and ranks them by confidence ($0.78$, $0.74$, and $0.66$). All three scenarios use the target command \texttt{logrotate -f foo.conf}. The highest-confidence scenario, \textit{Race open against newly created logrotate output} ($0.78$), pairs this command with the pair command \texttt{sh -c 'while [ ! -e foo ]; do :; done; cat foo'}. This scenario targets the \texttt{open}, \texttt{chmod}, and \texttt{fchmod} system calls. Table~\ref{tab:plan-680798} presents the resulting reproduction plan and the three scenarios ranked by confidence.

\begin{table*}[t]
\centering
\caption{Reproduction plan generated by the Planner (GPT-5.4) for Redhat Buzgilla \#680798}
\label{tab:plan-680798}
\scalebox{0.82}{
\begin{tabular}{p{0.13\linewidth}p{0.26\linewidth}p{0.26\linewidth}p{0.26\linewidth}}
\toprule
 & Scenario 1 & Scenario 2 & Scenario 3 \\
\midrule
Name & Race open against newly created logrotate output & Poll for permissive creation window & Repeated open attempts during rotation \\
Target cmd & \texttt{logrotate -f foo.conf} & \texttt{logrotate -f foo.conf} & \texttt{logrotate -f foo.conf} \\
Pair cmd & \texttt{sh -c 'while [ ! -e foo ]; do :; done; cat foo'} & \texttt{sh -c 'while [ ! -e foo ]; do :; done; head -c 4096 foo'} & \texttt{sh -c 'while :; do cat foo >/dev/null \&\& break; done; cat foo'} \\
Targeted syscalls & open, chmod, fchmod & open, creat, chmod, fchmod & open, chmod \\
Confidence & $0.78$ & $0.74$ & $0.66$ \\
\bottomrule
\end{tabular}}
\end{table*}

\noindent
\textbf{iv. Linter.}
The \texttt{Linter}\new{, an LLM call that uses the same backing model without external linters,} checks the lead scenario, $\mathit{plan}[0]$ (Alg.~\ref{alg:workflow}, line 7), for shell syntax errors \new{only. It does not flag destructive or racy commands, because they run in an isolated container and are intentional. The \texttt{Linter} is a reflection step on the commands that the LLM proposes}. If it detects any issues, it returns a \texttt{LintResult} with \texttt{valid = false} and a list of error messages. The orchestrator then re-invokes the planning step using the same enriched context, up to $\mathit{maxRetries}$ times within the current batch. The \texttt{Linter} also flags low-confidence scenarios by setting \textit{flagged low confidence} when the lead scenario's confidence score falls below 0.5. This flag is included in the final result for analysis but does not prevent execution.

For our given example, the Linter validated the lead scenario as \texttt{valid} with no errors;
since its $0.78$ confidence exceeds $0.5$, \textit{flagged low confidence} stayed false
and no synthesis retry was triggered.

\subsection{Reproduction Phase}
In the \textit{reproduction phase}, the pipeline additionally invokes the ScriptGen, Executor, and \new{Verifier} agents over every scenario in the plan. If the entire batch is exhausted without a successful reproduction, the orchestrator regenerates a new plan using the accumulated failure evidence, up to a configurable maximum of $\mathit{maxBatches}$ batches.

\noindent
\textbf{v. ScriptGen.}
For each scenario $\mathit{plan}[i]$, the ScriptGen sub-agent generates a complete, executable Bash reproduction script (Alg.~\ref{alg:workflow}, line 11) from the enriched context, the scenario's command specification, and the cumulative feedback record, the union of $\mathit{history}$ (all prior-batch results) and $\mathit{batchAttempts}$ restricted to scenarios $0\ldots i-1$.

The script follows a four-step template. (1) \textit{Setup}: it initializes the Intel Pin instrumentation path, creates an isolated working directory under \texttt{/tmp}, and defines required variables. (2) \textit{Victim}: it launches the target process under Intel Pin and pipes its output for real-time race-window detection. (3) \textit{Concurrent actions}: it executes the scenario’s pair process commands in order when the Pin instrumentation emits a “Race window opened” signal. (4) \textit{Observation}: \new{it prints the raw final state (file listings, permission modes, link targets) and does not judge it. The script contains no check and emits no verdict token, so the Verifier decides the outcome independently. ScriptGen also emits a second script, the \textit{happy} script, which runs only the victim without the pair commands and serves as the Verifier's baseline.}

The agent treats the scenario specification as authoritative. It constructs Step 2 directly from \texttt{target\_process\_cmd} without substituting another victim and executes all pair process commands in the specified order without adding or removing steps. Instead of relying on a single prior verdict, the agent consumes the ordered sequence of \texttt{ScenarioAttemptResult} objects from all previously attempted scenarios in the batch. It uses this history to avoid previously failed command patterns and to leverage partial syscall signals observed in earlier runs.

For RHB-680798, the ScriptGen synthesized the four-step script for the lead scenario: setup creating an isolated \texttt{/tmp/rhbz-680798} working directory with the \texttt{foo.conf} rotation config; the victim launching \texttt{logrotate -f foo.conf} under Intel Pin; the concurrent reader firing on the ``Race window opened'' signal; and \new{a final observation step that lists the rotated files with their permission modes.}

\noindent
\textbf{vi. Executor.}
The \texttt{Executor} writes the generated script to the per-bug scenario directory on the host, manages the lifecycle of the scenario-specific Docker container, and executes the script inside the container (Alg.~\ref{alg:workflow}, line 12). It handles container lifecycle adaptively by inspecting the container state and either using a running container, restarting a stopped container, or building and launching a new container.

Execution runs under a configurable timeout (default \new{90} seconds). \new{The returned \texttt{ExecutionResult} carries the raw standard output, standard error, and exit code of each run. It does not set a verdict. The Verifier sets the \texttt{reproduced} flag. The Executor runs the happy and repro scripts back to back in the same container and restores the files the scripts touch between runs.}

For RHB-680798, the Executor ran the lead-scenario script inside the scenario's Docker
container with exit code $0$. The Pin output printed ``Race window opened'', and the pair command \texttt{cat foo/bar} then printed the file contents. Table~\ref{tab:attempts-680798} summarises the per-scenario execution outcomes.

\begin{table}[t]
\centering
\caption{Per-scenario execution outcomes produced by the Executor and \new{Verifier} for RHB-680798.}
\label{tab:attempts-680798}
\scalebox{0.8}{
\begin{tabular}{cp{0.35\linewidth}ll}
\toprule
\# & Scenario& Time (s) & Verdict \\
\midrule
1 & Race open against newly created logrotate output & $1.81$ & REPRODUCED \\
2 & Poll for permissive creation window  & $1.32$ & NOT REPRODUCED \\
3 & Repeated open attempts during rotation  & $1.28$ & REPRODUCED \\
\bottomrule
\end{tabular}}
\end{table}

\noindent
\textbf{vii. \new{Verifier.}}
\new{The \texttt{Verifier} determines whether a script reproduces the bug (Alg.~\ref{alg:workflow}, line 13) using independent success criteria rather than trusting the script's output. First, it derives free-text criteria from the bug report alone, covering the symptom type, victim binary, and affected resource, and freezes them before observing any script or execution output to prevent result-dependent judgments.}

\new{Second, the \texttt{Verifier} compares the reproduction against a \textit{happy path}, which runs only the victim without pair commands. An LLM judge examines the bug report, frozen criteria, both scripts, and raw execution artifacts (stdout, stderr, file state, and Pin trace). A reproduction counts as a hit only if the reported symptom appears in the reproduction but not in the happy path. The \texttt{Verifier} also validates that each cited excerpt appears verbatim in an artifact or script, rejecting the verdict if no valid excerpts remain.}
\new{To account for race flakiness, the \texttt{Verifier} executes both scripts three times in the same container and independently judges each repro run. It returns \textit{confirmed} if a strict majority are hits, \textit{need review} if exactly one is a hit, and \textit{not reproduced} otherwise. The first two verdicts count as reproduced. The \texttt{Verifier} packages the verdict, hit count, per-run reasoning, and cited evidence into a \texttt{ScenarioAttemptResult}, which the orchestrator appends to $\mathit{batchAttempts}$ before proceeding to the next scenario.}

\new{\textbf{Manual verification.} Because an LLM judge determines the verdicts, we manually inspect every scenario labeled \textit{confirmed} or \textit{need review}, including scripts, logs, and PIN traces from all six runs, as well as the judge's reasoning. We also manually reproduce each bug using \Name{}'s generated artifacts. We count a reproduction as true only when the artifacts confirm the reported symptom in reproduction runs but not in happy runs, and manual reproduction validates the result.}

\new{For our example report RHB-680798, the judge found that the repro runs printed the contents of \texttt{foo/bar} during the Pin-marked race window, while the happy runs showed only the normal create and \texttt{fchmod} calls and no leaked read. A majority of the three repro runs were hits, so the Verifier labeled the scenario confirmed and kept the evidence lines ``Race window opened'' and ``secret''. Manual inspection of the traces agreed with this verdict. An earlier scenario of the same run failed because its logrotate configuration was malformed. The judge's note on that failure, that the script must fix the configuration syntax, went into the next plan.}


%% file: sections/evaluation.tex
\section{Experimental Evaluation}
We implement \Name{} as an automated agent that helps developers reproduce bugs. We store each bug as a self-contained Docker~\cite{merkel2014docker} scenario. Each scenario includes a \texttt{Dockerfile}, a service composition file, and metadata that describes the bug and its execution environment. To faithfully recreate the original environment, we use the exact vulnerable version reported in the bug report.

We retrieve bug reports using a unified fetcher that supports all three trackers and extracts the issue title and full description. Without any preprocessing  we provide the bug report directly to the Extractor agent. We detect race windows using Intel Pin \cite{luk2005pin}, a dynamic binary instrumentation framework. \new{We chose Intel Pin because it is open-source, instruments unmodified binaries, identifies when the race window opens to trigger the pair process at the appropriate moment, and provides execution traces as evidence independent of the generated scripts. Moreover, prior work in this area has widely adopted Pin~\cite{zaman2022redpro, zaman2019scminer, zaman2026syspro, 10.1145/3242887.3242889}.} We use Python 3.12\cite{python} with pydantic-ai~\cite{pydantic_ai} as our agentic framework to implement sub-agents. 



Because fully automated system-level concurrency bug reproduction is a new setting, we evaluate \Name{} with two frontier models from the same family that differ in capability and price: GPT-5.4 and its smaller, cheaper variant GPT-5.4-mini. To probe generality across providers and model generations (RQ4), we additionally evaluate three further frontier models: GPT-4o, Gemini-2.5-flash, and the newer Gemini-3.1-flash-lite. All support the tool calling that \Name{} requires.

For reproducibility, we use deterministic decoding ($Temperature{=}0.0$), cache all reports, and preserve every execution artifact (scripts, traces, logs, verdicts).


We aim to address the following research questions (RQs) in our study:

\begin{itemize}
    \item \textbf{RQ1}: How effective and efficient \Name{} is? 
    \item \textbf{RQ2}: \new{How much does different component contribute to the overall performance of \Name{}?}
    \item \textbf{RQ3}: What are the costs of \Name{}?
    \item      \textbf{RQ4}: How the framework perform with new frontier models?  
 \end{itemize}

\subsection{Experimental Setup}
\subsubsection{Benchmarks}
\label{sec:benchmarks}
To evaluate the effectiveness of \Name{}, we use the bug reports collected by the existing research project SysPro~\cite{zaman2026syspro}, which provides a benchmark of reproducible system-level concurrency bugs. We selected this benchmark because it constitutes the largest publicly available dataset of system-level concurrency bug reports among existing studies~\cite{zaman2019scminer, yu2017descry, rattanasuksun2016rrf} in this research area. The dataset has 20 Linux userspace race-condition bug reports collected from Red Hat Bugzilla, Debian, GNU bug tracking system\new{ (9, 8, and 3 reports, respectively)}. \new{Two of these reports (\texttt{debian-304556} and \texttt{rhbz-155760}) each bundle three programs (\texttt{mkdir}, \texttt{mknod}, and \texttt{mkfifo}) that share one race description but have their own commands and system calls. We therefore treat every affected program as one \emph{program-level bug}, which gives a total of 24 bugs (Table~\ref{tab:rq1-perbug}, one row per bug; the six split rows carry a \texttt{-mkdir}, \texttt{-mknod}, or \texttt{-mkfifo} suffix). The report is the input unit and the program-level bug is the evaluation unit, so unless stated otherwise, all counts, Pass@1 values, and percentages in this paper use the 24 program-level bugs as the denominator which is similar like SysPro~\cite{zaman2026syspro}.}
For each bug, we record the tracker identifier, affected version, manually verified ground-truth target and pair commands, and the associated system calls.

\new{\noindent\textbf{Manual vs.\ generated artifacts.} 
Following prior work, DESCRY~\cite{yu2017descry} and SysPro~\cite{zaman2026syspro}, we assume a prepared environment with the vulnerable application installed. Two graduate students prepared each environment, including a Docker image with the vulnerable package version, Intel Pin, the bug-specific Pin tool, and scenario metadata (e.g., package path). Given only the bug report and metadata, \Name{} automatically generates the scenarios, scripts, execution logs, and verdicts. Our replication package~\cite{sysconagent} separates prepared files (\texttt{data/test/}) from generated artifacts (\texttt{results/}).}

\begin{table*}[ht!]
\centering
\caption{\new{Reproduction results for the 24 program-level bugs}.}
\label{tab:rq1-perbug}
\setlength{\tabcolsep}{3pt}
\small
\scalebox{0.79}{
\begin{tabular}{ll *{5}{cccc}}
\toprule
& & \multicolumn{12}{c}{GPT} & \multicolumn{8}{c}{Gemini-Flash} \\
\cmidrule(lr){3-14}\cmidrule(lr){15-22}
& & \multicolumn{4}{c}{\texttt{5.4}} & \multicolumn{4}{c}{\texttt{5.4-mini}} & \multicolumn{4}{c}{\texttt{4o}} & \multicolumn{4}{c}{\texttt{2.5}} & \multicolumn{4}{c}{\texttt{3.1-lite}} \\
\cmidrule(lr){3-6}\cmidrule(lr){7-10}\cmidrule(lr){11-14}\cmidrule(lr){15-18}\cmidrule(lr){19-22}
Prog. & Bug ID & B & S & R & T(s) & B & S & R & T(s) & B & S & R & T(s) & B & S & R & T(s) & B & S & R & T(s) \\
\midrule
bzip2 & deb-56386  & 1 & 4 & 1 & 119 & 1 & 3 & 1 & 125 & 1 & 2 & 1 & 34 & 1 & 4 & 1 & 135 & 3 & 3 & -- & 76 \\
find  & deb-67782  & 1 & 4 & 1 & 203 & 2 & 4 & 2 & 201 & 3 & 3 & 3 & 35 & -- & -- & \ding{55} & -- & 3 & 6 & -- & 103 \\
bash  & deb-283702 & 1 & 2 & 1 & 120 & 3 & 3 & -- & 148 & 2 & 6 & 2 & 108 & 1 & 2 & 1 & 187 & 2 & 2 & 2 & 65 \\
bzip2 & deb-303300 & 1 & 4 & 1 & 180 & 1 & 4 & 1 & 186 & 2 & 2 & 2 & 40 & 1 & 1 & 1 & 57 & 1 & 1 & 1 & 33 \\
gzip  & deb-303927 & 2 & 6 & 2 & 307 & 1 & 2 & 1 & 119 & 3 & 6 & -- & 76 & 1 & 1 & 1 & 57 & 1 & 1 & 1 & 36 \\
ln    & deb-357140 & 2 & 5 & 2 & 314 & 3 & 6 & -- & 663 & 1 & 2 & 1 & 28 & 3 & 6 & -- & 168 & 1 & 2 & 1 & 44 \\
locate & deb-461585 & 2 & 8 & 2 & 185 & 3 & 5 & -- & 228 & 3 & 3 & -- & 42 & -- & -- & \ding{55} & -- & 3 & 3 & -- & 77 \\
mkdir & deb-304556-mkdir & 1 & 3 & 1 & 127 & 2 & 4 & 2 & 250 & 1 & 1 & 1 & 30 & 1 & 1 & 1 & 118 & 1 & 1 & 1 & 40 \\
mknod & deb-304556-mknod & 1 & 3 & 1 & 203 & 1 & 2 & 1 & 146 & -- & -- & \ding{55} & -- & 1 & 1 & 1 & 118 & -- & -- & \ding{55} & -- \\
mkfifo & deb-304556-mkfifo & 1 & 3 & 1 & 136 & 2 & 3 & 2 & 155 & -- & -- & \ding{55} & -- & 1 & 1 & -- & 118 & -- & -- & \ding{55} & -- \\
\midrule
chmod & gnu-11108  & 1 & 3 & 1 & 106 & 3 & 5 & -- & 208 & 3 & 6 & -- & 53 & 3 & 3 & -- & 461 & 3 & 4 & -- & 92 \\
chmod & gnu-32772  & 1 & 3 & 1 & 228 & 2 & 2 & 2 & 136 & 1 & 2 & 1 & 43 & 1 & 1 & 1 & 54 & 1 & 1 & 1 & 69 \\
tail  & gnu-548439 & 3 & 9 & -- & 442 & 3 & 4 & 3 & 776 & -- & -- & \ding{55} & -- & -- & -- & \ding{55} & -- & 2 & 2 & 2 & 72 \\
\midrule
bzip2 & rhbz-155744  & 1 & 3 & 1 & 122 & 2 & 3 & 2 & 126 & 1 & 2 & 1 & 24 & -- & -- & \ding{55} & -- & 1 & 1 & 1 & 37 \\
gzip  & rhbz-155746  & 1 & 4 & 1 & 229 & 2 & 3 & 2 & 293 & 3 & 6 & 3 & 63 & -- & -- & \ding{55} & -- & 2 & 2 & 2 & 72 \\
mv    & rhbz-438076  & 1 & 4 & 1 & 222 & 2 & 2 & 2 & 121 & 1 & 3 & 1 & 48 & -- & -- & \ding{55} & -- & 1 & 1 & 1 & 30 \\
logrotate & rhbz-680798 & 2 & 5 & 2 & 279 & 3 & 3 & -- & 115 & 3 & 9 & -- & 88 & -- & -- & \ding{55} & -- & 2 & 3 & 2 & 73 \\
mv    & rhbz-1166570 & 1 & 3 & 1 & 125 & 1 & 3 & 1 & 183 & 1 & 1 & 1 & 20 & 3 & 3 & 3 & 346 & 1 & 1 & 1 & 35 \\
mv    & rhbz-1166578 & 1 & 3 & 1 & 126 & 1 & 1 & 1 & 74 & 1 & 2 & 1 & 36 & -- & -- & \ding{55} & -- & 1 & 1 & 1 & 33 \\
pxz   & rhbz-1182024 & 1 & 3 & 1 & 223 & 2 & 2 & 2 & 336 & 3 & 3 & 3 & 66 & -- & -- & \ding{55} & -- & 1 & 2 & 1 & 59 \\
rm    & rhbz-1211300 & 1 & 3 & 1 & 193 & 1 & 2 & 1 & 61 & 3 & 3 & -- & 47 & 1 & 4 & 1 & 798 & 1 & 1 & 1 & 33 \\
mkdir & rhbz-155760-mkdir & 1 & 3 & 1 & 151 & 3 & 6 & 3 & 297 & 1 & 1 & 1 & 17 & -- & -- & \ding{55} & -- & 2 & 1 & 1 & 55 \\
mknod & rhbz-155760-mknod & 1 & 3 & 1 & 147 & 1 & 1 & 1 & 72 & 1 & 1 & 1 & 17 & -- & -- & \ding{55} & -- & -- & -- & \ding{55} & -- \\
mkfifo & rhbz-155760-mkfifo & 1 & 3 & 1 & 159 & 1 & 2 & 1 & 144 & -- & -- & \ding{55} & -- & -- & -- & \ding{55} & -- & -- & -- & \ding{55} & -- \\
\bottomrule
\end{tabular}}
\begin{flushleft}
\scriptsize{
\emph{Prog.}\ is the affected program;
\emph{B}\ and \emph{S}\ are the numbers of plan batches and executed scenarios;
\emph{R}\ is the batch in which reproduction first succeeded (``--'' if the bug was
not reproduced,\ding{55} if the run errored before producing a verdict);
\emph{T}\ is the end-to-end reproduction time in seconds.
}
\end{flushleft}

\end{table*}

\new{\subsubsection{Implementation Details}
\label{sec:impl}
We implement all sub-agents using PydanticAI and use a single backing model across agents in each experiment, with temperature set to $0$. Each sub-agent validates its outputs against a schema and retries failed validations a bounded number of times. Following the template in Fig.~\ref{fig:prompt-template}, we use zero-shot prompts for all sub-agents except ScriptGen, which includes two worked examples illustrating script layouts for victims that exit and run until killed. These examples use placeholder commands and file names and are unrelated to the 24 benchmark bugs. All prompts treat retrieved text as data, not instructions, and instruct models to leave fields empty rather than infer missing information. All prompts are available in our replication package~\cite{sysconagent} (agents folder).

The Enricher's source-code retrieval (Sec.~\ref{sec:approach-enricher}) follows RepGen~\cite{shah2026repgen}. We use \texttt{text-embedding-3-small} for its low cost and suitability for our small C programs. Following RepGen, we pass the 20 nearest chunks to the reranker and retain the top three to provide relevant code without unnecessarily lengthening the scenario prompt.

We limit the Planner to three attempts per batch (\texttt{maxRetries}) and the pipeline to three batches (\texttt{maxBatches}) to bound execution cost while allowing feedback-driven refinement. Each execution has a 90-second timeout, based on our manual reproduction experience with the slowest bug (approximately 65 seconds). The Verifier executes each script three times and uses majority voting to determine reproduction. We selected these parameters through development trials and manual reproduction experience and applied them consistently across all bugs and models.}

\begin{figure}[t]
\centering
\caption{\new{Structure of the system prompts of the sub-agents}}
\label{fig:prompt-template}
{\setlength{\fboxsep}{5pt}
\fcolorbox{black}{black!5}{\parbox{0.92\columnwidth}{\footnotesize
\texttt{\textbf{Role.} You are a <role> for Linux race-condition bugs. Given <inputs>, your task is <task>.}

\texttt{\textbf{Inputs.} <input 1>, <input 2>, ... <optional feedback from earlier attempts>.}

\texttt{\textbf{Instructions.} <steps the agent must follow>.}

\texttt{\textbf{Constraints.} <what the agent must not change or invent>.}

\texttt{\textbf{Output schema.} Return one JSON object that matches <schema>.}

\texttt{\textbf{Example.} <worked example> (ScriptGen only)}
}}}
\end{figure}


\subsubsection{Evaluation Metrics}
\label{sec:metrics}
We evaluate \Name{} along three dimensions: end-to-end reproduction effectiveness, Iterative Mechanism Contribution, and cost.

\noindent
\textbf{Reproduction Effectiveness.}
To evaluate the effectiveness of \Name{}, we use the \textbf{Pass@1} metric~\cite{chen2021codex}. Pass@$k$ measures the probability that at least one of $k$ generated samples reproduces a bug. We set $k=1$, so Pass@1 measures the fraction of bugs that \Name{} reproduces in a single end-to-end run. For a dataset of $N=24$ program-level bugs, we compute Pass@1 as:
\[
\text{Pass@1} = \frac{1}{N}\sum_{i=1}^{N} \mathbf{1}[\text{bug } i \text{ reproduced}],
\]

where the indicator function equals $1$ if \Name{} reproduces bug $i$ and $0$ otherwise. \new{We consider a bug reproduced when the Verifier labels a scenario \textit{confirmed} or \textit{need review}, that is, when the reported symptom appears in at least one of three repro runs and not in the happy runs. We checked every confirmed and need-review verdict manually. Our replication package~\cite{sysconagent} keeps the verdict, judge reasoning, evidence, and the scripts, logs, and Pin traces of every judged scenario.}

We report Pass@1 for the entire dataset and for each issue tracker separately. Although \Name{} explores multiple scenarios across plan batches, it performs this exploration within a single automated execution. Therefore, we count it as one attempt rather than multiple samples.

\noindent
\new{\textbf{Component Contribution.} We run a leave-one-stage-out ablation with GPT-5.4-mini on all $24$ bugs, removing the Enricher, the Planner with the Linter, or the execution feedback in turn. We report Pass@1, average time per bug, and average attempts (executed scenarios over all plan batches) per variant.}

\noindent
\textbf{Cost.}
We report the mean end-to-end reproduction time per bug, the average number of plan \emph{batches} (full regenerations) and executed \emph{scenarios} per bug, and the LLM token usage.

%% file: sections/results.tex
\section{Result Analysis}

Table~\ref{tab:rq1-perbug} presents the reproduction results. For each bug report we examine the number of batches (B), the total number of executed scenarios (S), the batch in which reproduction first succeeded (R) and the reproduction time in seconds (T) for all the models.
\begin{figure}[hb]
\centering
\includegraphics[scale= 0.5]{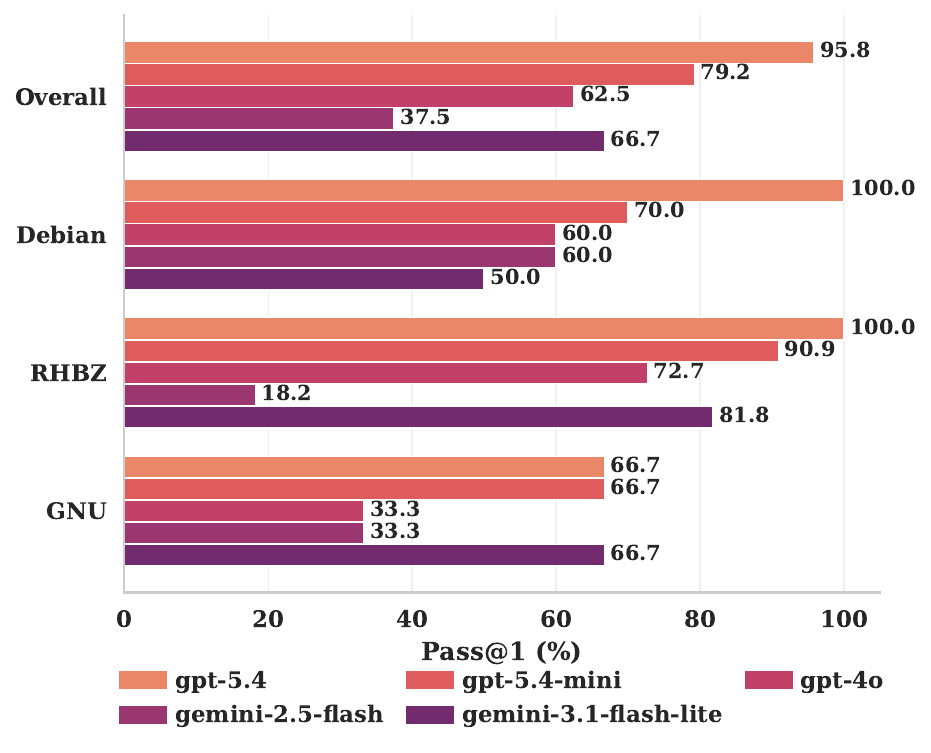}
\caption{Program-level Pass@1 ($24$ bugs) of \Name{} by backing model, overall and per bug source.}
\label{fig:success}
\end{figure}

\subsection{RQ1: Effectiveness and Efficiency of \Name{}}
\label{sec:rq1}
\noindent
\textbf{Effectiveness.}
Column 5 of Table~\ref{tab:rq1-perbug} shows that \Name{} reproduces \new{23 of 24 bugs} with GPT-5.4, achieving the highest Pass@1 success rate of \new{$95.8\%$}. \Name{} fails to reproduce one bug (Row 13 in Table~\ref{tab:rq1-perbug}), \textit{gnu-548439}. For \textit{gnu-548439}, the bug report does not provide sufficient context to infer the inputs needed for reproduction. 
With GPT-5.4-mini, GPT-4o, Gemini-2.5-flash, and Gemini-3.1-flash-lite, \Name{} achieves Pass@1 success rates of \new{$79.2\%$ ($19/24$)}, $62.5\%$ ($15/24$), $37.5\%$ ($9/24$), and $66.7\%$ ($16/24$), respectively.

Figure~\ref{fig:success} shows the Pass@1 effectiveness distribution across all the bug tracking systems. Debian reports are reproduced most consistently. Every model reproduces at least half of them, and GPT-5.4 reaches $100\%$ ($10/10$). Red Hat Bugzilla and GNU cases are far more sensitive to model capability. The weaker models collapse on them. \new{For example, Gemini-2.5-flash reproduces only $18.2\%$ ($2/11$) of the Red Hat Bugzilla bugs.} Therefore, \Name{} is 95.8\% effective in reproducing system-level concurrency bugs automatically by using bug reports.

\ignore{
\begin{table*}[t]
\centering
\caption{Aggregate effectiveness and efficiency of \Name{} by backing model.
Pass@1 is over the $24$ program-level bugs
The batch, scenario, and time columns are averaged over the runs that completed without error.}
\label{tab:rq1-aggregate}
\small
\begin{tabular}{lcccccc}
\toprule
Model & \#Bugs & Repro. & Pass@1 (\%) & \makecell{Avg. Batches} & \makecell{Avg. Scen.} & \makecell{Avg. Time (s)} \\
\midrule
GPT-5.4               & 24 & 23 & 95.8 & 1.25 & 3.92 & 193.6 \\
GPT-5.4-mini          & 24 & 19 & 79.2 & 1.92 & 3.12 & 215.3 \\
GPT-4o                & 24 & 15 & 62.5 & 1.90 & 3.20 & 45.7 \\
\midrule
Gemini-2.5-flash$^{\ddagger}$ & 24 & 9 & 37.5 & 1.50 & 2.33 & 218.0 \\
Gemini-3.1-flash-lite & 24 & 16 & 66.7 & 1.65 & 1.95 & 56.8 \\
\bottomrule
\end{tabular}

\smallskip
\end{table*}
}

\noindent
\new{\textbf{Robustness across repeated runs.} 
To mitigate the effects of LLM non-determinism and evaluate the robustness of \Name{}, we ran the full pipeline three times on all $24$ bugs with GPT-5.4-mini (with no reasoning effort), using the same configuration in each run. Each run starts from the bug report and produces its own scripts and final verdict, and we evaluated each run with the same verification protocol. Pass@1 is $19$ of $24$ in every run, and the runs agree on every bug, with the same $19$ bugs reproduced in all three runs.}

\begin{figure}[t]
\centering
\includegraphics[scale=0.42]{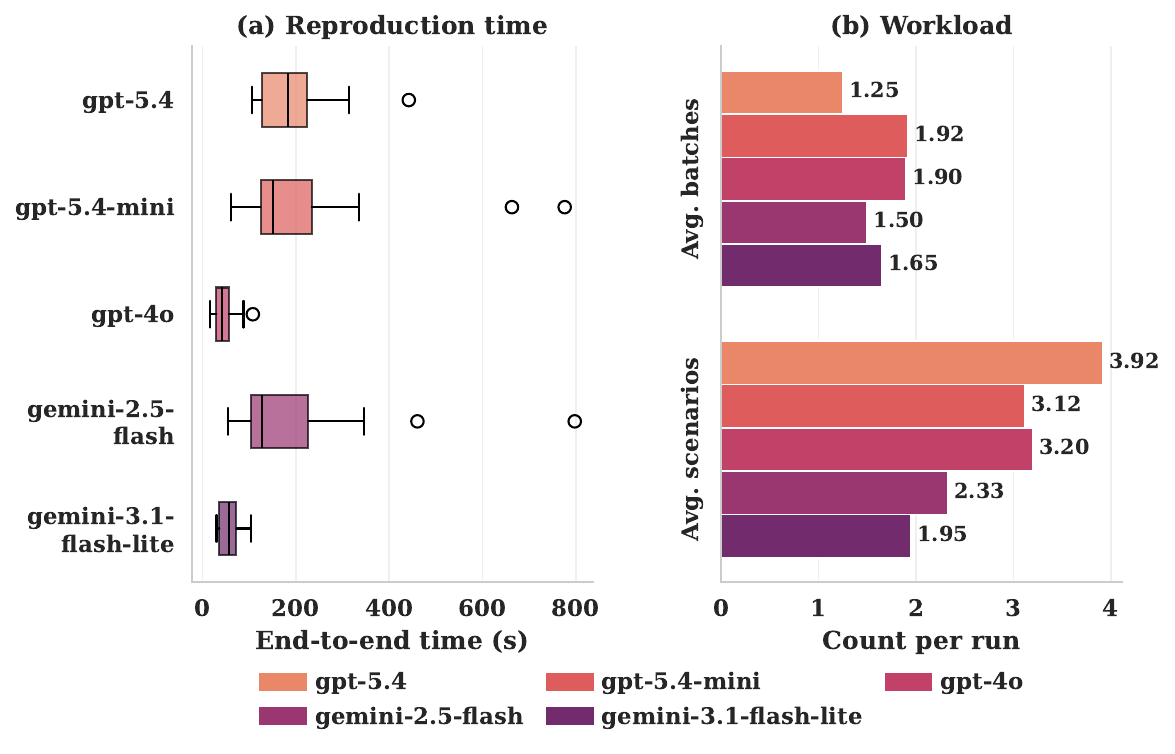}
\caption{Efficiency of \Name{}: (a) end-to-end reproduction time distribution and
(b) average plan batches and executed scenarios per run, for each model.}
\label{fig:efficiency}
\end{figure}

\noindent
\textbf{Efficiency.}
\new{\Name{} reaches a verdict in under four minutes on average for every backing model.} Figure~\ref{fig:efficiency} shows the distribution of end-to-end reproduction time, average batches and average scenarios per bug. \new{With GPT-5.4, \Name{} produces 3.92 scenarios in 1.25 batches on average with a mean time to reproduce (MTTR) 193.6 seconds per bug. For GPT-5.4-mini, GPT-4o, Gemini-2.5-flash and Gemini-3.1-flash-lite, MTTR values are 215.3 seconds, 45.7 seconds, 218.0 seconds, 56.8 seconds respectively}. 
\new{Across all five models \Name{} regenerates between $1.25$ and $1.92$ plan batches and executes between $1.95$ and $3.92$ scenarios per run on average. GPT-5.4 needs only $1.25$ batches because it more often reproduces a bug on the first batch, but it executes the most scenarios ($3.92$). GPT-5.4-mini regenerates $1.92$ batches and runs $3.12$ scenarios per bug, and its MTTR ($215.3$ s) is among the longest of the five models.}

\new{
Table~\ref{tab:rq1-baseline} compares \Name{} with SysPro~\cite{zaman2026syspro}. SysPro reports the same 95.8\% effectiveness, reproducing 23 of 24 bugs. However, SysPro requires manually created test cases when reports omit input specifications. In our benchmark, 13 reports lack target-process inputs and 20 lack pair-process inputs, which \Name{} infers automatically. Since SysPro does not report the effort required for manual test-case creation, overall effectiveness cannot be directly compared. \Name{} takes an average of 3.2 minutes per bug, compared with SysPro's 8.9 minutes (range: 0.64--59.09), excluding manual test-case creation.}

\new{Following prior work, DESCRY~\cite{yu2017descry} and SysPro~\cite{zaman2026syspro}, we also attempted manual reproduction using stress testing within a two-hour time limit. However, none of the bugs could be reproduced within this period. In contrast, \Name{} reproduces bugs in an average of 3.2 minutes, substantially reducing reproduction time compared with manual stress testing.}


\begin{table}[t]
\centering
\caption{Efficiency of \Name{} (GPT 5.4) relative to SysPro\cite{zaman2026syspro}} 
\label{tab:rq1-baseline} 
\scalebox{0.85}{
\begin{tabular}{lccc}
\toprule
Approach & Manual effort & Time & Fully automated? \\
\midrule
\Name{}            & None         & 3.2min & \checkmark \\
SysPro & Required           & 8.9min             & \ding{55} \\
\bottomrule
\end{tabular}}
\end{table}

\noindent
\new{\textbf{Comparison with LLM-only and single-agent baselines.}
We compare \Name{} against an LLM-only baseline and a single-agent baseline, using the same model, bug report, and Docker image across all approaches. \emph{LLM-only} generates a script in one call and executes it. \emph{MiniSWEAgent} is a single-agent bash loop built on mini-swe-agent~\cite{mini_swe_agent} that writes, runs, and revises a script over three rounds. Neither has the Pin tool or the multi-agent pipeline. An independent LLM judge scores both baselines, and a bug counts as reproduced if the judge accepts at least one of three repro runs. We also manually validate the results. Table~\ref{tab:rq1-baselines} shows the results.}

\begin{table}[t]
\centering
\caption{\new{Reproduced bugs (out of 24) for LLM-only, MiniSWEAgent (Single Agent) and \Name{}, by backing model.}}
\label{tab:rq1-baselines}
\new{
\scalebox{0.8}{
\begin{tabular}{lccc|cc}
\toprule
& \multicolumn{3}{c|}{\textbf{GPT}} & \multicolumn{2}{c}{\textbf{Gemini-Flash}} \\
\cmidrule(lr){2-4}\cmidrule(lr){5-6}
\textbf{Approach} & \textbf{5.4} & \textbf{5.4-mini} & \textbf{4o} & \textbf{2.5} & \textbf{3.1-lite} \\
\midrule
LLM-only & 1 & 4 & 5 & 4 & 12 \\
MiniSWEAgent & 5 & 9 & 7 & 0 & 10 \\
\Name{} & \textbf{23} & \textbf{19} & \textbf{15} & \textbf{9} & \textbf{16} \\
\bottomrule
\end{tabular}}}
\end{table}

\new{\Name{} reproduces the most bugs under every backing model. With GPT-5.4 it reproduces 23 of 24 bugs, against 5 for MiniSWEAgent and 1 for LLM-only, and with GPT-5.4-mini it reproduces 19, against 9 and 4. Execution feedback alone helps the baselines on the GPT models, where MiniSWEAgent beats LLM-only, but it does not close the gap to \Name{}. On the Gemini models the feedback loop does not even help, as LLM-only beats MiniSWEAgent (4 versus 0 and 12 versus 10). Overall, the baselines reproduce at most 12 of the 24 bugs, against 23 at most for \Name{} with GPT-5.4. These results show that the gain comes from the multi-agent design and not from the backing model or the feedback loop alone.}

\subsection{RQ2: Contribution of Different Components}
\label{sec:rq2}
\new{
We conduct a leave-one-component-out ablation on all $24$ bugs, removing one component at a time while keeping the remaining components and configurations unchanged. We evaluate three variants: w/o(without) Enricher, which excludes syscall metadata, source snippets, and pre-reasoned scenarios; w/o Planner and Linter, which allows ScriptGen to use the Enricher's scenarios directly; and w/o Feedback, which excludes previous attempt results from subsequent planning and script generation. The Extractor, Executor, verifier criteria, and judge remain unchanged. We report Pass@1, average execution time per bug, and average number of executed scenarios across all plan batches. To make four complete runs per bug computationally feasible, we use GPT-5.4-mini, which costs $1.7\times$ less per bug than GPT-5.4 (\$0.072 vs. \$0.125, RQ3), while achieving 79.2\% reproduction in RQ1.
}

\begin{table}[t]
\centering
\new{
\caption{Impact of different components in \Name{} with GPT-5.4-mini (24 bugs).}
\label{tab:rq2-ablation}
\scalebox{0.85}{
\begin{tabular}{lccc}
\toprule
Variant & Pass@1 & Avg. time (s) & Avg. attempts \\
\midrule
w/o Enricher & 50.00\% & 134.4 & 2.33 \\
w/o Planner and Linter & 70.83\% & 399.9 & 7.12 \\
w/o Feedback & 37.50\% & 158.9 & 3.38 \\
\midrule
\textbf{\Name{} (Full)} & \textbf{79.17\%} & 215.3 & 3.12 \\
\bottomrule
\end{tabular}}
}
\end{table}

\new{
Table~\ref{tab:rq2-ablation} shows that removing any component lowers Pass@1, so every component contributes. Execution feedback has the largest impact: without it, Pass@1 drops from $79.17\%$ to $37.50\%$.
Without feedback, the Planner and ScriptGen never see why an earlier attempt failed, so they cannot repair it in the next batch.

Removing the Enricher reduces Pass@1 to $50.00\%$, since the Planner must infer scenarios from the bug context alone. This variant is the fastest ($134.4$ s) with the fewest attempts ($2.33$), because the Planner proposes only one or two scenarios per batch.

Removing the Planner and the Linter has the smallest effect on Pass@1 ($70.83\%$), but raises the time from $215.3$ s to $399.9$ s and the attempts from $3.12$ to $7.12$. ScriptGen then executes three to four unfiltered scenarios per batch, so the Planner and the Linter mainly make the search efficient.
}




\subsection{RQ3: Costs}
\label{sec:rq3}

\begin{figure}[t]
\centering
\includegraphics[scale =0.35]{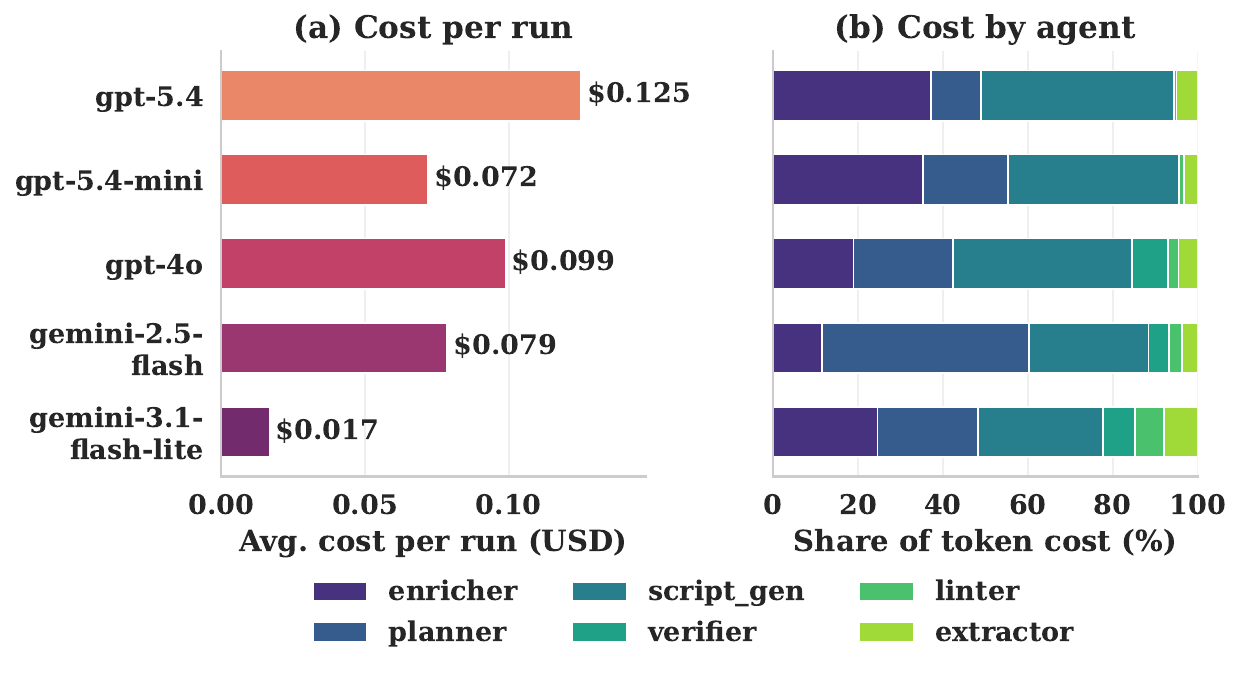}
\caption{Cost analysis: (a) average cost per run by model and (b) the share of
token cost attributable to each agent.}
\label{fig:cost}
\end{figure}

We measure cost using the monetary spend and token volume recorded by Langfuse~\cite{langfuse} across all agent calls. Figure~\ref{fig:cost} breaks down the per-bug cost by agent. \new{Figure~\ref{fig:cost}(a) shows the mean cost per end-to-end run for each backing model, ranging from $0.017$ with Gemini-3.1-flash-lite to $0.125$ with GPT-5.4. Figure~\ref{fig:cost}(b) normalizes each model's cost to $100\%$ and shows the contribution of each agent. Across all models, the three generative agents (\texttt{ScriptGen}, \texttt{Planner}, and \texttt{Enricher}) account for most of the cost. In contrast, the \texttt{Linter}, \texttt{Verifier}, and \texttt{Extractor} contribute relatively little, while the \texttt{Executor} incurs no LLM cost.}

\ignore{
\begin{table*}[t]
\centering
\caption{Cost of \Name{} by backing model. The per-run token volume is comparable
across models; the cost differences are driven primarily by per-token price.
Per-run averages are over the runs with recorded traces ($20$, $19$, $19$, $9$,
and $20$ respectively); cost per reproduction is normalized by the program-level
successes ($22$, $13$, $15$, $8$, and $16$). Gemini-2.5-flash totals
reflect only its $9$ completed runs. \commenthm{Need to describe in text.}}
\label{tab:rq3-cost}
\footnotesize
\begin{tabular}{lccccc}
\toprule
& \multicolumn{3}{c}{GPT} & \multicolumn{2}{c}{\textbf{Gemini-Flash}} \\
\cmidrule(lr){2-4} \cmidrule(lr){5-6}
Model & 5.4 & 5.4-mini & 4o & 2.5 & \texttt{3.5-lite} \\
\midrule
Total tokens
& 1.32\,M
& 1.32\,M
& 0.60\,M
& 0.59\,M
& 0.69\,M \\

Total cost
& \$5.20
& \$1.40
& \$1.98
& \$0.86
& \$0.34 \\

Avg.\ tokens
& 65.9\,K
& 69.5\,K
& 31.4\,K
& 66.0\,K
& 34.3\,K \\

Avg.\ cost
& \$0.260
& \$0.074
& \$0.104
& \$0.096
& \$0.017 \\

Cost / reproduction
& \$0.236
& \$0.091
& \$0.132
& \$0.108
& \$0.021 \\
\bottomrule
\end{tabular}
\end{table*}
}

\noindent
\textbf{Cost-effectiveness trade-off.}
\Name{} is inexpensive across all models, with a per-bug cost ranging from $0.017$ (Gemini-3.1-flash-lite) to $0.125$ (GPT-5.4). Comparing the two GPT-5.4 variants shows that cost does not follow token volume alone. GPT-5.4-mini consumes $2.1\times$ more tokens per run ($77.1$,K vs. $37.0$,K), yet GPT-5.4 costs $1.7\times$ more per run because of its higher per-token price. Across all five models, per-bug token consumption ranges from $30$ to $77$,K. Considering only reproduced bugs, GPT-5.4-mini costs $0.091$ per successful reproduction, compared with $0.125$ for GPT-5.4. Thus, the smaller model is more economical per successful reproduction but reproduces only $79.2\%$ of the bugs. In contrast, GPT-5.4 achieves $95.8\%$ reproduction at an additional cost of only $0.053$ per bug.

\noindent
\textbf{Cost Distribution.}
The token consumption is dominated by the generative sub-agents Planner, ScriptGen, and Enricher. With GPT-5.4,
Planner, ScriptGen, and the
Enricher sub-agent together account for the large majority of
token consumption, while the Linter, Verifier, and Extractor
are comparatively cheap and the Executor incurs no LLM cost (Figure~\ref{fig:cost}). Optimizing prompt and context size for the generative agents can further reduce cost.

\ignore{
\Name{} reproduces system-level concurrency
bugs for cents per run (a median of $\$0.07$--$\$0.26$, and as little as $\$0.017$
with Gemini-3.1-flash-lite). Because per-run token usage is nearly
constant across models, total spend tracks the backing model's per-token price
rather than any change in framework behavior, and the bill is concentrated in the
three generative agents. The cheapest capable model reproduces a bug for
$\approx\$0.021$ -- about $11\times$ cheaper than GPT-5.4 -- so the
practical decision is a coverage--cost trade-off: spend more for GPT-5.4's
$91.7\%$ ceiling, or run a frontier-lite model at a fraction of the cost when
$\sim\!65\%$ coverage suffices.
}

\subsection{RQ4: Generalization to New Frontier Models}
\label{sec:rq4}
To test the generalizability of \Name{} we test it with older and latest models from both GPT and Gemini family.
Within the GPT family, Pass@1 rises from $62.5\%$ with the older GPT-4o to
$95.8\%$ with the newer GPT-5.4. Within the Gemini family it nearly
doubles, from $37.5\%$ with Gemini-2.5-flash to $66.7\%$ with
Gemini-3.1-flash-lite. In both families the newer frontier model
reproduces strictly more bugs with no change to \Name{}, so the framework
improves with the model improvement. As the backing models improve, reproduction coverage
improves without any changes. Notably, Gemini-3.1-flash-lite matches
GPT-4o's coverage while being the cheapest of all five models
($\approx\$0.021$ per reproduction), making the newest lightweight model the most
cost-effective choice.

The older model of gemini family, Gemini-2.5-flash, struggles to reproduce executable scripts as $12$ of
its $24$ runs errored before producing a usable trace (predominantly the Red Hat
Bugzilla reports), so its $37.5\%$ Pass@1 and per-run averages are computed over
the $12$ completed runs. But the newer Gemini-3.1-flash-lite errors in only $4$ of its $24$ runs.

%% file: sections/related-work.tex
\section{Related Work}

Prior work related to \textsc{SysConAgent} falls into two main areas. The first studies system-level concurrency bug reproduction, where the key challenge is to reason about interacting processes, shared resources, and failure-inducing interleavings. The second explores LLM-based and agentic techniques for software engineering, including approaches that generate reproduction scripts or issue-reproducing tests from natural-language reports.

\noindent
\textbf{System-Level Concurrency Bug Reproduction.}
Reproducing system-level concurrency bugs has historically required substantial program-analysis expertise and manual effort. RRF~\cite{rattanasuksun2016rrf} reproduces process-level races by combining static analysis, kernel event reporting, and injected yield points to observe system-level events and amplify candidate race windows. However, it assumes that the relevant processes, inputs, configurations, and shared resources have already been identified from the bug report. DESCRY~\cite{yu2017descry} reproduces system-level concurrency failures using source code and field logs. It maps logs to program locations, synthesizes failure-inducing inputs, and generates interleaving schedules for deterministic replay. However, it relies on execution evidence rather than deriving reproduction scenarios directly from bug reports.

SysPro~\cite{zaman2026syspro} is the closest predecessor to \textsc{SysConAgent}. It reproduces concurrency bugs from bug reports through system-call extraction, source mapping, input generation, and PIN-based interleaving enforcement. However, it relies on a fixed pipeline of classical NLP, information retrieval, and static analysis, with manual assistance when inputs are missing. In contrast, \textsc{SysConAgent} uses LLM-based multi-agent collaboration with iterative refinement guided by execution feedback.

\noindent
\textbf{LLM-Based Agentic Bug Reproduction.}
Recent work has explored LLM-based agents for diverse software engineering tasks, including model checking~\cite{zuo2025pat}, GUI testing~\cite{chen2025beyond}, code generation~\cite{zhang2024pair}, program repair~\cite{bouzenia2024repairagent}, root-cause analysis~\cite{roy2024exploring}, and repository-level issue resolution~\cite{gao2025trae}, while benchmarks such as SWE-bench~\cite{jimenez2024swe} have driven progress on repository-level issue resolution. However, we focus here on work that most directly addresses bug or issue reproduction.

AEGIS~\cite{wang2025aegis} reproduces bugs from issue descriptions by retrieving relevant code, generating reproduction scripts, and refining them using execution feedback. However, it targets general repository-level bugs rather than system-level concurrency failures involving interacting processes, shared OS resources, and system-call interleavings. Agents in the Sandbox~\cite{yapaugci2025agents} investigates LLM-agent-based reproduction of crash bugs in Minecraft. It converts crash reports into structured steps and executes them using a vision-based agent and macro API. However, it focuses on interactive game crashes rather than low-level system behavior involving process coordination and system-call ordering.

Other work generates issue-reproducing tests. Issue2Test~\cite{nashid2025issue2test} produces test cases from issue reports using project context and iterative feedback, while BLAST~\cite{kitsios2025automated} combines LLMs with search-based testing to generate issue-reproducing tests from issue-patch pairs\new{, and ReProAgent~\cite{zhang2026reproagent} organizes test generation into four agent stages (localization, root cause analysis, test planning, and test generation) evaluated on SWT-bench}. \new{RepGen~\cite{shah2026repgen} (``Imitation Game'') similarly reproduces deep learning bugs with a retrieved context, a plan, and a generate-validate-refine loop.} These approaches show the value of grounding reproduction in issue descriptions and refining generated artifacts through execution feedback. However, they primarily target test-case \new{or deep learning bug} generation and do not model bug reproduction as a coordination problem between concurrent processes. \new{RepGen, for example, does not address the paired-process inputs, the race window, and the system-call interleaving that these bugs need, which \Name{} supplies with a Pin signal and an independent Verifier.}

%% file: sections/threats.tex
\section{Threats to Validity}

\noindent\textbf{Internal Validity.}
A potential internal threat arises from relying on LLM-generated plans and scripts, as the same backing LLM may propagate systematic errors across stages. We mitigate this through multi-agent validation: the Planner ranks scenarios, the Linter checks commands, and the Executor tests scripts in Docker, using execution feedback to refine subsequent plans.
\new{Deterministic settings improve consistency but cannot eliminate LLM non-determinism~\cite{openai_chat_api,google_vertex_parameters} or execution timing variability. Sec.~\ref{sec:rq1} reports three repeated runs with GPT-5.4-mini. However, rerunning failed bugs makes the observed agreement an upper estimate of pipeline stability, and three runs cannot fully characterize variability. Additionally, implementation parameters (Sec.~\ref{sec:impl}) were selected through preliminary trials and manual reproduction experience, potentially introducing evaluation bias. Although we apply consistent settings across bugs and models, alternative choices may affect absolute Pass@1.}

\noindent\textbf{Construct Validity.}
A possible construct threat comes from how reproduction success is measured. \new{\Name{} reports a bug as reproduced when the Verifier labels a scenario confirmed or need review. Because the Verifier relies on an LLM judge, it may accept a partial reproduction or miss a valid one. To limit this threat, the generated script emits no verdict, the Verifier fixes its success criteria from the bug report before it sees any output, and a repro run counts as a hit only if the symptom appears in it and not in the happy runs, with every cited excerpt found verbatim in an artifact. We manually checked every confirmed and need-review verdict against our own reproductions, so this check is not independent. We also did not check not-reproduced verdicts, so judge false negatives may cause us to underestimate Pass@1.}

\noindent\textbf{External Validity.}
\new{Our evaluation covers 24 userspace system-level concurrency bugs from Red Hat Bugzilla~\cite{redhat}, Debian BTS~\cite{debian}, and GNU Debbugs~\cite{gnudebbugs}. Thus, our findings may not generalize to kernel-level software, distributed systems, or closed-source environments. However, these bugs represent the target failure class of \textsc{SysConAgent}, involving shared operating-system resources, interacting processes, and failure-inducing system-call interleavings.}\new{Data contamination is another potential threat, as models may have encountered these public bug reports, fixes, or discussions during training. The LLM-only baseline (Table~\ref{tab:rq1-baselines}) suggests that memorization alone does not explain our results: using the same models and reports, it reproduces only 1--5 of 24 bugs for four of the five models (12 for Gemini-3.1-flash-lite), substantially fewer than \Name{}. However, partial memorization cannot be ruled out.}

\noindent\textbf{Conclusion Validity.}
Our results reflect \textsc{SysConAgent}'s performance on the evaluated set of bugs and model configurations. Because the evaluation includes a limited number of cases, a few difficult bugs may affect the overall Pass@1 score. Also, LLM behavior and pricing can change over time, so the reported effectiveness and cost should be viewed as a snapshot of the evaluated setting. \new{ We run \Name{} 3 times for GPT-5.4-mini with same set up to minimize threats to conclusion validity. }

%% file: sections/conclusion.tex
\section{Conclusion and Future Work}
We presented \Name{}, the first fully automated multi-agent framework that reproduces system-level concurrency bugs directly from natural-language bug reports. \Name{} follows the same three steps a developer would take: it analyzes the report, plans candidate scenarios, and reproduces them in a closed feedback loop. On 24 real-world bugs, \Name{} reproduces up to \new{$95.8\%$} of them at Pass@1 in about \new{$3.2$} minutes per bug, without any manual effort. It works across five different models and gets stronger as the backing model improves.

\Name{} still misses a few bugs whose race window is very narrow, where the generated scripts never hit the buggy interleaving. In future work, we plan to improve timing control so these tight windows can be triggered more reliably. We also plan to extend \Name{} to more programs and bug sources, and to reduce cost by tuning the prompts and context of the generative agents. \new{Finally, we plan to study the practical benefit of \Name{} for developers in a user study that compares reproduction time and success with and without the tool.}